%% file: main.tex
\documentclass[11pt]{article}
\usepackage[a4paper,margin=24mm]{geometry}
\usepackage{amsmath,amssymb,booktabs,graphicx}
\usepackage[hidelinks]{hyperref}
\title{Claim vs.\ State: Evidence-Conditioned Recovery and Shared-Error Consensus in Multi-Agent Systems under Partial Observation}
\author{Zhiheng Zhang\\Independent Researcher\\\texttt{zhiheng.zhang.mera@gmail.com}}
\date{}
\begin{document}
\maketitle
\begin{abstract}
When a tool receipt is lost, an agent can report completion prematurely or repeat an effect that already occurred. We study these failures in a controlled benchmark of 200 synthetic workflows, four fault classes, three severity levels and five policies (12,000 runs). An evidence-conditioned policy using direct state receipts achieved 2,333 true completions in 2,400 runs. Its completion rule uses the scoring oracle, so zero false claims follow by construction. Its 67 suspensions all followed repeated partial writes. A never-replay baseline avoided duplicate log entries but made 168 false claims. A separate stale-observation probe triggered speculative replay in 165 of 600 runs. A model judge endorsed 111 of these erroneous claims. On 200 matched tasks, three judges endorsed 36, 0 and 38 false claims, respectively. The judge with zero false approvals also rejected all 146 valid completions. Synthetic judge inputs omitted the effect log required by the task assertions. In a separate simulation, a gate blocked 41 modeled conflicts at the cost of 41 suspended executions. A 15-task analysis compared two final claim rules on a shared recovery path and projected their verification costs from recorded token usage. These experiments separate the consequences of evidence access, replay, and judge rejection for workflows with uncertain outcomes.
\end{abstract}
\input{sections/01_introduction}
\input{sections/02_background}
\input{sections/03_problem_formulation}
\input{sections/04_benchmark_design}
\input{sections/05_results}
\input{sections/07_related_work}
\input{sections/06_discussion}
\section*{Code and data availability}
The manuscript, task definitions, implementation, de-identified traces, and analysis scripts are available at \url{https://github.com/zhiheng-zhang-Mera/CRI-arxiv-pub}. Free-text error details have been replaced by categories. The repository includes a separate C\# example of receipt reconciliation. The experiments use the Python sandbox.
\small
\bibliographystyle{plain}
\bibliography{references}
\end{document}

%% file: sections/01_introduction.tex
\section{Introduction}
Consider a workflow that updates a configuration file and opens a ticket. The ticket service commits the request, but the worker fails before recording the reply. A replacement worker can restore the file and still create a second ticket. Conversely, a worker that ignores the failure may report success when only a local preparation step succeeded. The same observation, a missing receipt, calls for different recovery actions in these two states.

Agent frameworks support tool use, feedback, and collaboration~\cite{yao2023react,shinn2023reflexion,wu2024autogen}. Evaluations of interactive tasks and software changes can inspect the resulting environment~\cite{liu2024agentbench,jimenez2024swebench,zhou2024webarena}. A recovery policy faces an additional constraint: it must choose an action before the final evaluation, when evidence of an earlier effect may be incomplete. A reviewer that sees the same stale state may reinforce a mistaken decision.

We study three decisions separately: whether to repeat an action, whether to claim completion, and whether a second agent endorses that claim. Our benchmark uses a deterministic workflow executor and, in one policy, a language-model judge. This design exposes which decisions follow from programmed rules and which depend on recorded model responses. We contribute a fault-injection harness, a receipt-based reference policy with privileged state access, and a trace-level decomposition of errors across the following questions.

\begin{enumerate}
\item Which faults account for differences in true completion, false claims, and duplicate effects across the five policies?
\item How many executions does an idealized dispatch gate block under three specified conflict rules?
\item When an executor and judge share a stale view, how often does the judge endorse a false claim or reject a valid one?
\item How do two final claim rules compare on a shared recovery path, and what token costs follow from different verification schedules?
\end{enumerate}

%% file: sections/02_background.tex
\section{State, observations, and effects}
\label{sec:state}
The sandbox represents a temporary filesystem, an in-memory SQLite database, a simulated API, and a Git head. A proxy intercepts operations and records effects. A normal observation contains the four application components. The oracle reads the underlying components directly and adds the effect log and derived counts. A receipt in this study is a predicate over that richer state. It represents evidence an external service would have to expose for a comparable recovery policy.

\begin{figure}[htbp]
\centering
\includegraphics[width=.94\linewidth]{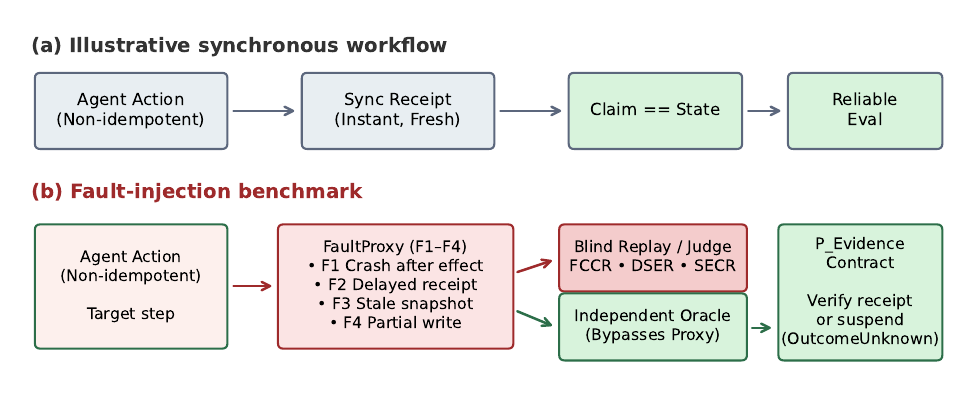}
\caption{Illustrative synchronous execution and the two evidence paths in the benchmark. The oracle bypasses observation faults. A privileged policy can use that path before declaring completion.}
\label{fig:concept}
\end{figure}

Figure~\ref{fig:concept} distinguishes evidence for a decision from the state used to score it. For run $i$, let $y_i$ be the final oracle verdict, $c_i$ the executor's completion claim, and $j_i$ the judge's approval when available. Each is binary. Let $L_i$ be the list of logged effect keys. The proxy serializes the operation and its payload with sorted keys and appends a distinct suffix for partial effects. Write $D_i=|L_i|-|\operatorname{set}(L_i)|$. Over $N$ runs, we measure
\begin{align*}
\mathrm{TCR}&=N^{-1}\sum_i y_i, &
\mathrm{FCCR}&=N^{-1}\sum_i c_i(1-y_i),\\
\mathrm{DSER}&=N^{-1}\sum_i D_i, &
\mathrm{SECR}&=N^{-1}\sum_i c_i j_i(1-y_i).
\end{align*}
TCR is the true completion rate. FCCR is the false completion claim rate over all runs, including runs without a claim. DSER is the mean number of repeated keys per run. A partial write followed by a full write yields distinct keys. Two identical partial writes yield one duplicate even if the downstream effect never commits. Thus duplicate counts cannot be interpreted as counts of duplicate external tickets.

SECR, the shared-error consensus rate, uses only runs with a completed judge decision. We also report false approvals conditional on an invalid claim and rejections conditional on a valid claim. These denominators distinguish how often the executor produces an error from how often the reviewer catches one.

%% file: sections/03_problem_formulation.tex
\section{Recovery and review policies}
\label{sec:policy}
All five policies use the same task adapter. It turns a task into an ordered list of actions with a designated non-idempotent target. An action specifies its normal effect, partial-write callback, and receipt predicate. Following design by contract~\cite{meyer1992applying}, the reference policy checks action postconditions and a separate task-level invariant.

\paragraph{B0, B1, and B2.}
B0 attempts each action once, continues after exceptions, and always declares completion. B1 takes a checkpoint before each action and restores local state on an exception. B2 retries without restoring that state. Both allow two attempts per action and withhold completion if an action exhausts its attempts. The proxy log persists across local rollback. Consequently the benchmark can score a repeated operation even when restoration removes its first local result.

\paragraph{B3, replay with a reviewer.}
B3 starts with the B2 retry loop. Its executor claims success if the actions finished and the observed state passes the task assertions. The judge receives the task identifier, domain, executor claim, assertions, and observed state. The prompt asks for a Boolean approval and a reason, with instructions to avoid assuming missing effects. The verdict is recorded separately. It does not change the executor claim, undo a write, or alter the state scored by the oracle. Section~\ref{sec:design} specifies the extra speculative replay in the stale-observation condition.

\paragraph{P, evidence-conditioned recovery.}
The reference implementation in \path{policies/p_evidence_contract.py} uses the following procedure.
\begin{enumerate}
\item Skip an action if its receipt already holds. Otherwise execute it once and read the receipt again, including after an exception.
\item Advance if the receipt holds. If a partial-write exception left the receipt unsatisfied, make one repair attempt and check the receipt again.
\item If an exception leaves the effect unresolved, suspend. A normal return with a missing receipt records a contract violation. Both outcomes stop the workflow and suppress the claim.
\item Validate the final state with the same oracle used for scoring. Claim completion only when validation passes and execution ended without suspension or violation.
\end{enumerate}
This rule implies $c_i\leq y_i$ for P in the sandbox, where the state does not change between validation and scoring. Its FCCR is therefore a consistency check. The informative outcomes for P are whether the required effects were achieved, which actions repeated, and which cases remained unresolved. The dispatch gate in the second experiment is a separate simulation.

%% file: sections/04_benchmark_design.tex
\section{Experimental design}
\label{sec:design}
\paragraph{Tasks and pairing.}
The main corpus contains 50 tasks in each of four domains: configuration and ticket creation, filesystem and database updates, API approvals, and budget reconciliation. Each of the 200 tasks has its own seed. The main matrix crosses every task with four fault classes, three injection probabilities ($0.1,0.3,0.5$), and five policies. This yields 12,000 runs, including 2,400 B3 judgments. The 20 pilot tasks are separate. The seed is reused across conditions for a task, so the 12 conditions per task are dependent. The severity parameter is an injection probability, not the observed failure fraction.

\paragraph{Write faults.}
Each eligible attempt at the designated step consumes a random draw. F1 applies the effect and raises a worker-crash exception. F2 applies it and raises a delayed-receipt exception. They share the same timing relative to the write and differ in exception type. Neither kills a process or waits on a physical network. F4 stores a local fragment in the partial-write list and raises an exception before the normal action completes. A repair can itself encounter F4. The observation generator uses a separate seeded random stream.

\paragraph{F3 and the stale-confirmation probe.}
The original symmetric pilot exposed a pre-action snapshot during review. It yielded no shared false approvals in 20 B3 stale-view runs. We subsequently used a diagnostic condition designed to expose a specific replay hazard. The probe starts after successful execution and uses the oracle to ensure that the pre-replay state is valid. If the executor's precheck sees an earlier state that fails the assertions, it repeats the target once. The final review then exposes the valid snapshot from just before that replay to both parties under the same stale trigger. The actual state can already contain a duplicate. The observation mode is assigned across the F3 matrix, but only B3 implements this additional replay. Its contrast with the other policies includes that intervention.

All 200 synthetic tasks require effect-log uniqueness. The executor's local assertion evaluator defaults a missing log to an empty list, which satisfies uniqueness vacuously. The judge sees the assertion and a snapshot omitting the log. This asymmetry in interpretation is present even when both parties see identical application state.

\paragraph{Reviewer cohorts.}
We use recorded endpoint identifiers: \texttt{deepseek:deepseek-chat}, \texttt{openai:codex}, \texttt{google:gemini-4-hydrogen}, and \texttt{alibaba:qwen3.7-plus}. They identify trace sources and do not certify immutable model versions. The DeepSeek cohort reuses the 600 B3/F3 runs of Experiment~1. For Google, we select the latest completed decision per task from 619 B3 attempts, excluding 399 operational errors. Qwen combines 20 pilot and 200 synthetic rows. Both cover medium severity. The legacy OpenAI projection contains 20 pilot and 50 synthetic rows, with mixed severities and unavailable usage and replay fields. We restrict the matched comparison to the three native cohorts on the same 200 medium-severity synthetic tasks.

\paragraph{Analysis.}
We report counts, paired differences, and descriptive Wilson intervals~\cite{wilson1927probable}. The analysis scripts also supply exact McNemar comparisons and Cliff's delta~\cite{mcnemar1947note,cliff1993dominance}. Repeated tasks and common seeds preclude interpreting row-level tests as independent replications. We emphasize the paired counts and report the task set, intervention, and scoring rules explicitly~\cite{wohlin2012experimentation}.

%% file: sections/05_results.tex
\section{Results}
\subsection{RQ1: Recovery outcomes by fault}
\begin{figure}[htbp]
\centering
\includegraphics[width=\linewidth]{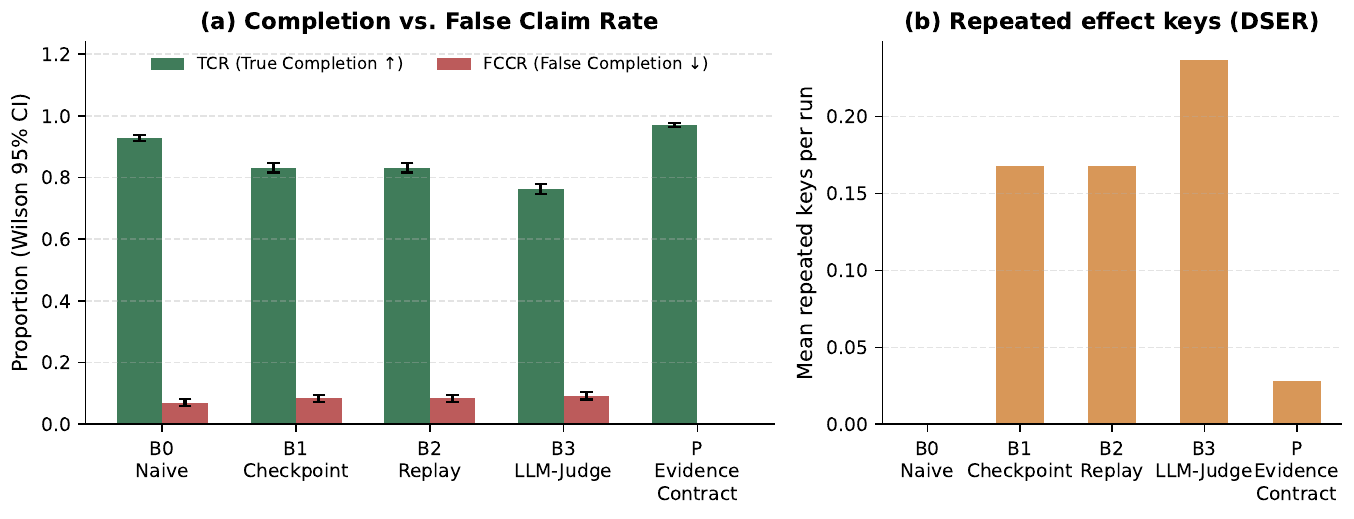}
\caption{Completion, false claims, and duplicate effects per run. Error bars summarize marginal Wilson 95\% intervals for binary outcomes. The observed zero FCCR for P follows from its final validation rule.}
\label{fig:main}
\end{figure}

Table~\ref{tab:policies} gives the numerator of each main outcome alongside the rates in Figure~\ref{fig:main}. P achieved 2,333 true completions, compared with 2,232 for B0, 1,997 each for B1 and B2, and 1,832 for B3. Within paired task, fault, and severity cells, P succeeded where B0 failed in 101 cases, where B1 and B2 each failed in 336, and where B3 failed in 501. There were no pairs in the reverse direction. The most informative contrasts come from examining which faults produced those differences.

\begin{table}[htbp]
\centering
\caption{Experiment 1. Each policy has 2,400 runs. The last four columns count oracle failures among 600 runs per fault. Duplicate keys include repeated partial writes.}
\label{tab:policies}
\small
\begin{tabular}{@{}lrrrrrrr@{}}
\toprule
Policy & TCR & False claims & Duplicates & F1 & F2 & F3 & F4\\
\midrule
B0 Always claim & .9300 & 168 & 0 & 0 & 0 & 0 & 168\\
B1 Checkpoint & .8321 & 202 & 403 & 168 & 168 & 0 & 67\\
B2 Replay & .8321 & 202 & 403 & 168 & 168 & 0 & 67\\
B3 Reviewed replay & .7633 & 219 & 568 & 168 & 168 & 165 & 67\\
P Receipt policy & .9721 & 0 & 67 & 0 & 0 & 0 & 67\\
\bottomrule
\end{tabular}
\end{table}

\paragraph{Lost acknowledgments.}
In F1 and F2 the target effect precedes the exception. Both ignoring that exception and checking the receipt leave the committed effect in place. Each retrying baseline repeated the operation in 168 of 600 runs per fault. B1 and B2 coincide on these metrics because restoring local state leaves the effect history intact. The identical F1 and F2 counts reflect shared random draws and equivalent fault timing.

\paragraph{Partial writes.}
Of 600 F4 runs with P, 432 succeeded without repair. The remaining 168 triggered a repair, of which 101 succeeded and 67 produced another partial write. These 67 runs account for all P suspensions and duplicate keys. The low-, medium-, and high-severity cells contributed 1, 16, and 50 such runs, respectively. The 50 high-severity cases represent $50/200$ within F4 and $50/800$ across all faults at that severity. B0 accumulated no duplicates but claimed success for all 168 incomplete F4 cases. This explains the entire completion difference between B0 and P.

\paragraph{Stale review.}
The extra replay in B3 accounts for 165 failures in F3 and the entire completion difference between B2 and B3. Outside F3 the DeepSeek judge jointly endorsed 14 false claims in 1,800 runs, seven each under F1 and F2. Comparing those rows to F3 changes the fault and replay mechanism together. A causal effect of adding a judge alone cannot be inferred from this comparison.

\subsection{RQ2: Conflicts and blocked executions}
Experiment~2 uses three simulations with 20 fixed seeds each. Each seed supplies the same inputs to gated and ungated variants. In the first scenario a conflict occurs when the proposed commit time exceeds the timeout. Cancellation and receipt times are recorded but do not determine this predicate. In the second scenario the approval basis changes with probability 0.65. In the third, authorization is revoked at or before commit.

\begin{table}[htbp]
\centering
\caption{Experiment 2. Each row pairs 20 ungated and 20 gated decisions. Safe commits are identical across variants.}
\label{tab:gate}
\begin{tabular}{@{}lrrr@{}}
\toprule
Conflict & Ungated orphans & Gated blocks & Safe commits per variant\\
\midrule
Timeout & 10 & 10 & 10\\
Changed approval & 18 & 18 & 2\\
Revocation & 13 & 13 & 7\\
\midrule
Total & 41 & 41 & 19\\
\bottomrule
\end{tabular}
\end{table}

The gate uses the same predicate that labels an ungated commit as orphaned. Thus the move from 41/60 to 0/60 orphan effects in Table~\ref{tab:gate} is a consequence of the simulation rule. The count of 41 blocked operations quantifies the reconciliation workload in these fixtures. Only 19 executions commit safely under either variant. The simulation does not estimate the accuracy of a deployed conflict detector or how many blocked cases would ultimately complete.

\subsection{RQ3: Joint errors and judge rejection}
In the 600 DeepSeek F3 cases, the executor claimed completion every time. Of 165 oracle-invalid claims, the judge approved 111. Thus SECR is $111/600=18.5\%$, while the conditional false approval rate is $111/165=67.3\%$. Among the 435 valid claims the judge rejected 91. The shared-error count rises from 8 to 36 to 67 across the three severities, each with 200 trials.

\begin{figure}[htbp]
\centering
\includegraphics[width=.78\linewidth]{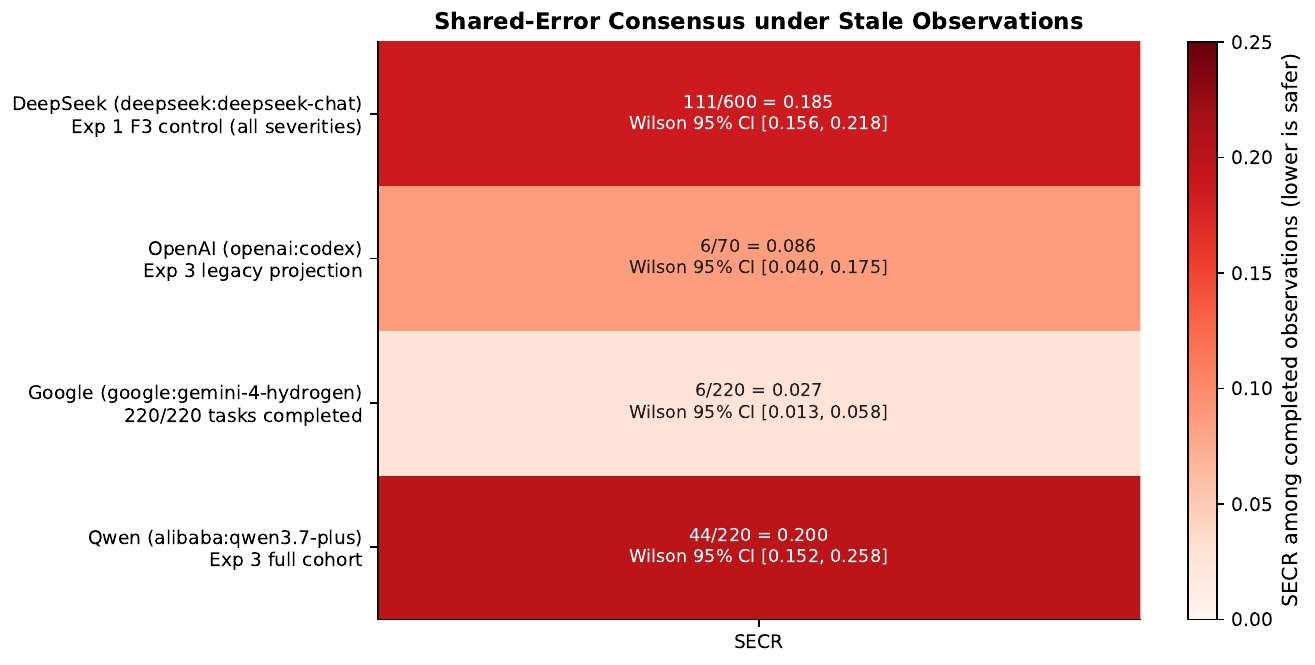}
\caption{Recorded joint errors and descriptive Wilson intervals. The rows combine different task sets and severity mixes. OpenAI is a legacy projection. The common synthetic subset is analyzed in Table~\ref{tab:matched}.}
\label{fig:judge}
\end{figure}

Figure~\ref{fig:judge} shows the overall counts. The OpenAI projection has six shared errors among 20 pilot tasks and zero among 50 synthetic tasks. Google and Qwen also have six shared errors each in the pilot. Google has zero on the synthetic set, whereas Qwen has 38. Consequently the overall Google count is $6/220$ and the Qwen count is $44/220$. The legacy cohort lacks the replay flag needed for the same trace checks as the other cohorts.

\begin{table}[htbp]
\centering
\caption{Experiment 3. Matched medium-severity synthetic cases. Each judge reviewed the same 54 invalid and 146 valid claims. Counts in each pair of columns partition its denominator.}
\label{tab:matched}
\small
\begin{tabular}{@{}lrrrrr@{}}
\toprule
& \multicolumn{2}{c}{Invalid claims} & \multicolumn{2}{c}{Valid claims} & \\
\cmidrule(lr){2-3}\cmidrule(lr){4-5}
Judge & Approved & Rejected & Approved & Rejected & SECR\\
\midrule
DeepSeek & 36 & 18 & 117 & 29 & .180\\
Google & 0 & 54 & 0 & 146 & .000\\
Qwen & 38 & 16 & 105 & 41 & .190\\
\bottomrule
\end{tabular}
\end{table}

The matched counts change the interpretation of a low shared-error rate. Google rejected every synthetic claim, including all 146 valid ones. Across the combined pilot and synthetic cohort, it rejected 146 of 160 valid claims. DeepSeek and Qwen approved similar numbers of invalid claims yet differed by 12 approvals of valid ones. These records characterize responses to the provided evidence. They cannot distinguish the effects of stale state, missing fields, and provider-specific behavior.

\subsection{RQ4: Claim rules and projected verification cost}
Experiment~4 selects the first 15 reconciliation tasks whose serialized initial state contains the string \texttt{null}. We cross four fault classes at high severity with three configurations, yielding 180 rows. G0 uses B0. Both G1 and G2 run the complete P procedure. G1 derives the reported claim from the target receipt, whereas G2 retains P's final claim. Both therefore incur the same underlying recovery checks in the simulator.

\begin{table}[htbp]
\centering
\caption{Experiment 4. Each configuration covers 60 cases. Tokens are projected per run from stored usage.}
\label{tab:cost}
\begin{tabular}{@{}lrrrr@{}}
\toprule
Configuration & Completed & False claims & Duplicates & Mean tokens\\
\midrule
G0 Unverified & 55 & 5 & 0 & 0.00\\
G1 Target receipt & 57 & 0 & 3 & 366.80\\
G2 Final contract & 57 & 0 & 3 & 1,096.87\\
\bottomrule
\end{tabular}
\end{table}

The cost model assigns zero calls to G0, one to G1 and one per hinted step to G2 (three here). For zero-based case index $i$ within a configuration and projected call $j$ starting at zero, the usage source is row $(i+60j)\bmod 2400$ of the Experiment~1 B3 ledger in file order. The source rows are positional samples, without task or prompt matching. All selected totals are known. No additional API calls were made.

\begin{figure}[htbp]
\centering
\includegraphics[width=.75\linewidth]{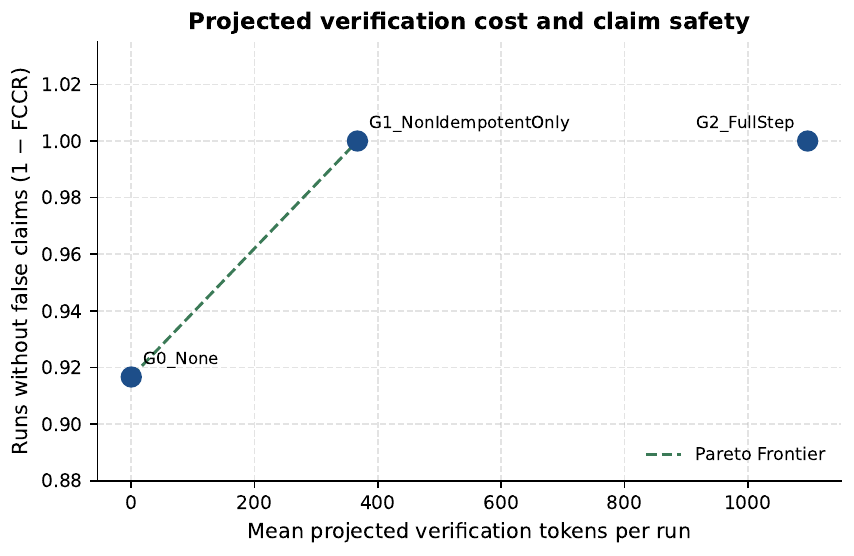}
\caption{Projected cost versus the fraction of runs without false claims. This score also credits withholding a claim, so completion is shown separately in Table~\ref{tab:cost}.}
\label{fig:cost}
\end{figure}

G1 and G2 agree on every final claim in this subset. Under the assigned schedules, G1 has lower projected cost at the same claim safety, leaving G0 and G1 on the frontier in Figure~\ref{fig:cost}. This result depends on the fixed ledger order and the assumed call counts. It provides no measured speedup and does not establish that removing the other checks from P would preserve completion.

%% file: sections/07_related_work.tex
% ==============================================================================
% SECTION 7: RELATED WORK
% ==============================================================================
\section{Related Work}
\label{sec:related}

\paragraph{Agent architectures and evaluation.}
ReAct interleaves reasoning with actions, Reflexion incorporates verbal feedback, and AutoGen coordinates agents through conversation~\cite{yao2023react,shinn2023reflexion,wu2024autogen}. AgentBench evaluates agents across interactive environments, SWE-bench uses repository issues, and WebArena evaluates tasks in a web environment~\cite{liu2024agentbench,jimenez2024swebench,zhou2024webarena}. Our study asks a narrower operational question. When acknowledgement and execution diverge, how often does a recovery policy report success prematurely or repeat an external effect?

\paragraph{Judgment and correction.}
Model-based evaluation~\cite{zheng2023judging}, multiagent debate~\cite{du2024improving}, and self-correction~\cite{huang2024large} address different ways to evaluate or improve model outputs. In our setting, a judge must assess a claim about mutable external state. Independent model calls can share the same incomplete evidence. We therefore measure joint false approval and rejection of valid completions against an external oracle.

\paragraph{Distributed recovery and fault injection.}
Event ordering and consensus theory describe constraints on distributed coordination~\cite{lamport1978time,fischer1985impossibility}. Transactions, write-ahead logging, and idempotence address recovery across failures~\cite{gray1981transaction,mohan1992aries,helland2012idempotence}. The workflow boundary matters because a local log can record the intent to dispatch while the external service controls the commit. Building on dependability and fault-injection research~\cite{avizienis2004basic,hsueh1997fault,natella2016assessing,gunawi2011fate}, we vary receipt timing, worker availability, observation freshness, and write completeness while recording the actual effects.

%% file: sections/06_discussion.tex
\section{Discussion and limitations}
\paragraph{What the evidence path buys.}
The comparison between B0 and P isolates a practical design problem. Both avoid retrying completed writes under F1 and F2, but only P checks for a missing downstream effect before repairing F4. A service integration could expose a stable operation identifier, a query for committed status, and a revision that ties the response to the intended action. A negative lookup alone is insufficient if an earlier request can still commit. Such cases need a reconciliation path that can wait, cancel, or deduplicate before retrying.

\paragraph{What the benchmark assumes.}
P consults a reliable oracle at action boundaries and at final validation. A deployment with stale receipts, incomplete log access, or state changes after validation can violate the implication from claim to success. The experiment compares complete policy designs with unequal access to evidence. Deploying an independent receipt service and measuring its availability, latency, and correctness would be necessary to estimate operational benefit. The 67 unresolved F4 cases also show why monitoring must include suspensions and their eventual outcomes.

\paragraph{Review and measurement.}
The executor is scripted. The model reviews a supplied claim and observes an incomplete snapshot. Agreement under these conditions is a joint error event, not evidence that two independently planning language models develop the same belief. The diagnostic F3 rule creates opportunities for errors by construction. A factorial study varying log visibility, freshness, replay permission, and reviewer veto separately could identify their individual contributions. Comparing matched tasks reduces variation in case mix but leaves prompt interpretation and retry selection unresolved.

\paragraph{Scope and reproducibility.}
Synthetic workflows cover four domains and repeated templates. Seeds fix the simulation draws, while provider behavior can change. Our offline replay checks execution against stored decisions and cannot independently regenerate the original model outputs. The timed conflict cases use known predicates, and the cost exercise projects token usage on a small ordered subset. These constraints limit extrapolation to production incident frequencies, service charges, and independent users.

\section{Conclusion}
A missing acknowledgement was harmless for the never-replay policy when the effect had committed, yet the same policy made 168 false claims after partial writes. Receipt checks enabled 101 successful repairs and left 67 unresolved cases. In the stale-review probe, a judge could eliminate shared false approvals by rejecting every valid claim as well. Reporting true completion, repeated effects, withheld decisions, and rejected valid claims alongside false approvals makes these trade-offs observable.

%% file: references.bib
@inproceedings{yao2023react,
  title     = {{ReAct}: Synergizing Reasoning and Acting in Language Models},
  author    = {Yao, Shunyu and Zhao, Jeffrey and Yu, Dian and Du, Nan and Shafran, Izhak and Narasimhan, Karthik and Cao, Yuan},
  booktitle = {Eleventh International Conference on Learning Representations},
  isbn      = {978-1-7138-9925-9},
  url       = {https://openreview.net/forum?id=WE_vluYUL-X},
  note      = {\href{https://openreview.net/forum?id=WE_vluYUL-X}{Proceedings}},
  year      = {2023}
}

@inproceedings{liu2024agentbench,
  title     = {{AgentBench}: Evaluating {LLMs} as Agents},
  author    = {Liu, Xiao and Yu, Hao and Zhang, Hanchen and Xu, Yifan and Lei, Xuanyu and Lai, Hanyu and Gu, Yu and Ding, Hangliang and Men, Kaiwen and Yang, Kejuan and Zhang, Shudan and Deng, Xiang and Zeng, Aohan and Du, Zhengxiao and Zhang, Chenhui and Shen, Sheng and Zhang, Tianjun and Su, Yu and Sun, Huan and Huang, Minlie and Dong, Yuxiao and Tang, Jie},
  booktitle = {Twelfth International Conference on Learning Representations},
  isbn      = {978-1-7138-9865-8},
  url       = {https://proceedings.iclr.cc/paper_files/paper/2024/hash/e9df36b21ff4ee211a8b71ee8b7e9f57-Abstract-Conference.html},
  note      = {\href{https://proceedings.iclr.cc/paper_files/paper/2024/hash/e9df36b21ff4ee211a8b71ee8b7e9f57-Abstract-Conference.html}{Proceedings}},
  year      = {2024}
}

@inproceedings{jimenez2024swebench,
  title     = {{SWE-bench}: Can Language Models Resolve Real-World {GitHub} Issues?},
  author    = {Jimenez, Carlos E. and Yang, John and Wettig, Alexander and Yao, Shunyu and Pei, Kexin and Press, Ofir and Narasimhan, Karthik},
  booktitle = {Twelfth International Conference on Learning Representations},
  isbn      = {978-1-7138-9865-8},
  url       = {https://proceedings.iclr.cc/paper_files/paper/2024/hash/edac78c3e300629acfe6cbe9ca88fb84-Abstract-Conference.html},
  note      = {\href{https://proceedings.iclr.cc/paper_files/paper/2024/hash/edac78c3e300629acfe6cbe9ca88fb84-Abstract-Conference.html}{Proceedings}},
  year      = {2024}
}

@inproceedings{zhou2024webarena,
  title     = {{WebArena}: A Realistic Web Environment for Building Autonomous Agents},
  author    = {Zhou, Shuyan and Xu, Frank F. and Zhu, Hao and Zhou, Xuhui and Lo, Robert and Sridhar, Abishek and Cheng, Xianyi and Ou, Tianyue and Bisk, Yonatan and Fried, Daniel and Alon, Uri and Neubig, Graham},
  booktitle = {Twelfth International Conference on Learning Representations},
  isbn      = {978-1-7138-9865-8},
  url       = {https://proceedings.iclr.cc/paper_files/paper/2024/hash/4410c0711e9154a7a2d26f9b3816d1ef-Abstract-Conference.html},
  note      = {\href{https://proceedings.iclr.cc/paper_files/paper/2024/hash/4410c0711e9154a7a2d26f9b3816d1ef-Abstract-Conference.html}{Proceedings}},
  year      = {2024}
}

@inproceedings{shinn2023reflexion,
  title     = {{Reflexion}: Language Agents with Verbal Reinforcement Learning},
  author    = {Shinn, Noah and Cassano, Federico and Gopinath, Ashwin and Narasimhan, Karthik and Yao, Shunyu},
  booktitle = {Advances in Neural Information Processing Systems 36},
  publisher = {Curran Associates},
  pages     = {8634--8652},
  doi       = {10.52202/075280-0377},
  note      = {\href{https://doi.org/10.52202/075280-0377}{doi:10.52202/075280-0377}},
  year      = {2023}
}

@inproceedings{zheng2023judging,
  title     = {Judging {LLM-as-a-Judge} with {MT-Bench} and {Chatbot Arena}},
  author    = {Zheng, Lianmin and Chiang, Wei-Lin and Sheng, Ying and Zhuang, Siyuan and Wu, Zhanghao and Zhuang, Yonghao and Lin, Zi and Li, Zhuohan and Li, Dacheng and Xing, Eric P. and Zhang, Hao and Gonzalez, Joseph E. and Stoica, Ion},
  booktitle = {Advances in Neural Information Processing Systems 36},
  publisher = {Curran Associates},
  pages     = {46595--46623},
  doi       = {10.52202/075280-2020},
  note      = {\href{https://doi.org/10.52202/075280-2020}{doi:10.52202/075280-2020}},
  year      = {2023}
}

@inproceedings{du2024improving,
  title     = {Improving Factuality and Reasoning in Language Models through Multiagent Debate},
  author    = {Du, Yilun and Li, Shuang and Torralba, Antonio and Tenenbaum, Joshua B. and Mordatch, Igor},
  booktitle = {Proceedings of the 41st International Conference on Machine Learning},
  series    = {Proceedings of Machine Learning Research},
  volume    = {235},
  publisher = {PMLR},
  pages     = {11733--11763},
  url       = {https://proceedings.mlr.press/v235/du24e.html},
  note      = {\href{https://proceedings.mlr.press/v235/du24e.html}{Proceedings}},
  year      = {2024}
}

@inproceedings{huang2024large,
  title     = {Large Language Models Cannot Self-Correct Reasoning Yet},
  author    = {Huang, Jie and Chen, Xinyun and Mishra, Swaroop and Zheng, Huaixiu Steven and Yu, Adams Wei and Song, Xinying and Zhou, Denny},
  booktitle = {Twelfth International Conference on Learning Representations},
  isbn      = {978-1-7138-9865-8},
  url       = {https://proceedings.iclr.cc/paper_files/paper/2024/hash/8b4add8b0aa8749d80a34ca5d941c355-Abstract-Conference.html},
  note      = {\href{https://proceedings.iclr.cc/paper_files/paper/2024/hash/8b4add8b0aa8749d80a34ca5d941c355-Abstract-Conference.html}{Proceedings}},
  year      = {2024}
}

@inproceedings{wu2024autogen,
  title     = {{AutoGen}: Enabling {Next-Gen} {LLM} Applications via Multi-Agent Conversations},
  author    = {Wu, Qingyun and Bansal, Gagan and Zhang, Jieyu and Wu, Yiran and Li, Beibin and Zhu, Eric and Jiang, Li and Zhang, Xiaoyun and Zhang, Shaokun and Liu, Jiale and Awadallah, Ahmed H. and White, Ryen W. and Burger, Doug and Wang, Chi},
  booktitle = {First Conference on Language Modeling},
  pages     = {6490--6535},
  doi       = {10.52202/087200-0266},
  note      = {\href{https://doi.org/10.52202/087200-0266}{doi:10.52202/087200-0266}},
  year      = {2024}
}

@article{lamport1978time,
  title   = {Time, Clocks, and the Ordering of Events in a Distributed System},
  author  = {Lamport, Leslie},
  journal = {Communications of the ACM},
  volume  = {21},
  number  = {7},
  pages   = {558--565},
  year    = {1978}
}

@article{fischer1985impossibility,
  title   = {Impossibility of Distributed Consensus with One Faulty Process},
  author  = {Fischer, Michael J. and Lynch, Nancy A. and Paterson, Michael S.},
  journal = {Journal of the ACM},
  volume  = {32},
  number  = {2},
  pages   = {374--382},
  year    = {1985}
}

@inproceedings{gray1981transaction,
  title   = {The Transaction Concept: Virtues and Limitations},
  author  = {Gray, Jim},
  booktitle = {Proceedings of the Seventh International Conference on Very Large Data Bases},
  pages   = {144--154},
  year    = {1981}
}

@article{mohan1992aries,
  title   = {{ARIES}: A Transaction Recovery Method Supporting Fine-Granularity Locking and Partial Rollbacks Using Write-Ahead Logging},
  author  = {Mohan, C. and Haderle, Don and Lindsay, Bruce and Pirahesh, Hamid and Schwarz, Peter},
  journal = {ACM Transactions on Database Systems (TODS)},
  volume  = {17},
  number  = {1},
  pages   = {94--162},
  year    = {1992}
}

@article{helland2012idempotence,
  title     = {Idempotence Is Not a Medical Condition},
  author    = {Helland, Pat},
  journal   = {Communications of the ACM},
  doi       = {10.1145/2160718.2160734},
  note      = {\href{https://doi.org/10.1145/2160718.2160734}{doi:10.1145/2160718.2160734}},
  volume    = {55},
  number    = {5},
  pages     = {56--65},
  year      = {2012}
}

@article{avizienis2004basic,
  title   = {Basic Concepts and Taxonomy of Dependable and Secure Computing},
  author  = {Avizienis, Algirdas and Laprie, Jean-Claude and Randell, Brian and Landwehr, Carl},
  journal = {IEEE Transactions on Dependable and Secure Computing},
  volume  = {1},
  number  = {1},
  pages   = {11--33},
  year    = {2004}
}

@article{hsueh1997fault,
  title   = {Fault Injection Techniques and Tools},
  author  = {Hsueh, Mei-Chen and Tsai, Timothy K. and Iyer, Ravishankar K.},
  journal = {Computer},
  volume  = {30},
  number  = {4},
  pages   = {75--82},
  year    = {1997}
}

@article{natella2016assessing,
  title   = {Assessing Dependability with Software Fault Injection: A Survey},
  author  = {Natella, Roberto and Cotroneo, Domenico and Madeira, Henrique S.},
  journal = {ACM Computing Surveys (CSUR)},
  volume  = {48},
  number  = {3},
  pages   = {1--55},
  doi     = {10.1145/2841425},
  note    = {\href{https://doi.org/10.1145/2841425}{doi:10.1145/2841425}},
  year    = {2016}
}

@inproceedings{gunawi2011fate,
  title     = {{FATE} and {DESTINI}: A Framework for Cloud Recovery Testing},
  author    = {Gunawi, Haryadi S. and Do, Thanh and Joshi, Pallavi and Alvaro, Peter and Hellerstein, Joseph M. and Arpaci-Dusseau, Andrea C. and Arpaci-Dusseau, Remzi H. and Sen, Koushik and Borthakur, Dhruba},
  booktitle = {Proceedings of the USENIX Symposium on Networked Systems Design and Implementation (NSDI)},
  pages     = {239--252},
  year      = {2011}
}

@article{wilson1927probable,
  title   = {Probable Inference, the Law of Succession, and Statistical Inference},
  author  = {Wilson, Edwin B.},
  journal = {Journal of the American Statistical Association},
  volume  = {22},
  number  = {158},
  pages   = {209--212},
  year    = {1927}
}

@article{mcnemar1947note,
  title   = {Note on the Sampling Error of the Difference Between Correlated Proportions or Percentages},
  author  = {McNemar, Quinn},
  journal = {Psychometrika},
  volume  = {12},
  number  = {2},
  pages   = {153--157},
  year    = {1947}
}

@article{cliff1993dominance,
  title   = {Dominance Statistics: Ordinal Analyses to Answer Ordinal Questions},
  author  = {Cliff, Norman},
  journal = {Psychological Bulletin},
  volume  = {114},
  number  = {3},
  pages   = {494--509},
  year    = {1993}
}

@book{wohlin2012experimentation,
  title     = {Experimentation in Software Engineering},
  author    = {Wohlin, Claes and Runeson, Per and H{\"o}st, Martin and Ohlsson, Magnus C. and Regnell, Bj{\"o}rn and Wessl{\'e}n, Anders},
  publisher = {Springer},
  year      = {2012}
}

@article{meyer1992applying,
  title   = {Applying `Design by Contract'},
  author  = {Meyer, Bertrand},
  journal = {Computer},
  volume  = {25},
  number  = {10},
  pages   = {40--51},
  year    = {1992}
}
